\documentclass{IEEEtran}
\usepackage[utf8]{inputenc} 
\usepackage[T1]{fontenc}
\usepackage{url}
\usepackage{tcolorbox}
\usepackage{cite}
\usepackage{amsmath} 

\usepackage[normalem]{ulem}
\usepackage{soul,times,amsfonts,amssymb,amsthm,bbm,mathrsfs,xcolor,graphicx,enumitem,booktabs,euscript,mathtools,nicefrac,float,graphicx,enumitem,braket}

\IfFileExists{TriangularLattice/figs/MIS-Z.jpg}{%
  \graphicspath{{TriangularLattice/}}%
}{}
\usepackage{cite}

\usepackage[unicode]{hyperref}
\hypersetup{
    colorlinks,
    linkcolor={blue!80!black},
    citecolor={blue!80!black},
    urlcolor={blue!80!black}
}
\usepackage[capitalize]{cleveref}
\newcommand\redout{\bgroup\markoverwith{\textcolor{red}{\rule[0.5ex]{2pt}{0.8pt}}}\ULon}

\newtheorem{theorem}{Theorem}[section]
\newtheorem{lemma}[theorem]{Lemma}

\newtheorem{proposition}[theorem]{Proposition}
\newtheorem{corollary}[theorem]{Corollary}

\theoremstyle{remark}
\newtheorem{remark}{Remark}

\makeatletter
\AtEndEnvironment{remark}{\hfill$\triangleleft$}
\makeatother
\makeatletter
\AtEndEnvironment{example}{\hfill$\triangleleft$}
\makeatother
\makeatletter
\renewcommand{\@makefnmark}{\hbox{\@textsuperscript{\normalfont\@thefnmark}}}
\makeatother

\newcommand\nc\newcommand
\nc\bfa{{\boldsymbol a}}\nc\bfA{{\boldsymbol A}}\nc\sA{{\EuScript A}}\nc\cA{{\mathcal A}}
\nc\bfb{{\boldsymbol b}}\nc\bfB{{\boldsymbol B}}\nc\cB{{\mathcal B}}\nc\sB{{\EuScript B}}
\nc\bfc{{\boldsymbol c}}\nc\bfC{{\boldsymbol C}}\nc\cC{{\mathscr C}}
\nc\bfd{{\boldsymbol d}}\nc\bfD{{\boldsymbol D}}\nc\cD{{\mathscr D}}
\nc\bfe{{\boldsymbol e}}\nc\bfE{{\boldsymbol E}}\nc\cE{{\mathcal E}}\nc\sE{{\mathscr E}}
\nc\bff{{\boldsymbol f}}\nc\bfF{{\boldsymbol F}}\nc\cF{{\mathscr F}}
\nc\bfg{{\boldsymbol g}}\nc\bfG{{\boldsymbol G}}\nc\cG{{\EuScript G}}\nc\sG{{\mathscr G}}
\nc\bfh{{\boldsymbol h}}\nc\bfH{{\boldsymbol H}}\nc\cH{{\mathcal H}}\nc\sH{{\mathscr H}}
\nc\bfi{{\boldsymbol i}}\nc\bfI{{\boldsymbol I}}\nc\cI{{\EuScript I}}\nc\sI{{\mathscr I}}
\nc\bfj{{\boldsymbol j}}\nc\bfJ{{\boldsymbol J}}\nc\cJ{{\EuScript J}}
\nc\bfk{{\boldsymbol k}}\nc\bfK{{\boldsymbol K}}\nc\cK{{\EuScript K}}
\nc\bfl{{\boldsymbol l}}\nc\bfL{{\boldsymbol L}}\nc\cL{{\EuScript L}}
\nc\bfm{{\boldsymbol m}}\nc\bfM{{\boldsymbol M}}\nc\cM{{\EuScript M}}\nc\sM{{\mathscr M}}
\nc\bfn{{\boldsymbol n}}\nc\bfN{{\boldsymbol N}}\nc\cN{{\EuScript N}}
\nc\bfo{{\boldsymbol o}}\nc\bfO{{\boldsymbol O}}\nc\cO{{\EuScript O}}\nc\sO{{\mathscr O}}
\nc\bfp{{\boldsymbol p}}\nc\bfP{{\boldsymbol P}}\nc\cP{{\EuScript P}}\nc\sP{{\mathscr P}}
\nc\bfq{{\boldsymbol q}}\nc\bfQ{{\boldsymbol Q}}\nc\cQ{{\mathcal Q}}
\nc\bfr{{\boldsymbol r}}\nc\bfR{{\boldsymbol R}}\nc\cR{{\EuScript R}}\nc\sR{{\mathscr R}}
\nc\bfs{{\boldsymbol s}}\nc\bfS{{\boldsymbol S}}\nc\cS{{\EuScript S}}
\nc\bft{{\boldsymbol t}}\nc\bfT{{\boldsymbol T}}\nc\cT{{\EuScript T}}\nc\sT{{\mathscr T}}
\nc\bfu{{\boldsymbol u}}\nc\bfU{{\boldsymbol U}}\nc\cU{{\EuScript U}}
\nc\bfv{{\boldsymbol v}}\nc\bfV{{\boldsymbol V}}\nc\cV{{\mathscr V}}
\nc\bfw{{\boldsymbol w}}\nc\bfW{{\boldsymbol W}}\nc\cW{{\mathscr W}}
\nc\bfx{{\boldsymbol x}}\nc\bfX{{\boldsymbol X}}\nc\cX{{\EuScript X}}
\nc\bfy{{\boldsymbol y}}\nc\bfY{{\boldsymbol Y}}\nc\cY{{\mathscr Y}}
\nc\bfz{{\boldsymbol z}}\nc\bfZ{{\boldsymbol Z}}\nc\cZ{{\EuScript Z}}
\nc{\1}{{\mathbbm{1}}}

\nc{\remove}[1]{}

\allowdisplaybreaks

\DeclareSymbolFont{bbold}{U}{bbold}{m}{n}
\DeclareSymbolFontAlphabet{\mathbbold}{bbold}

\DeclareMathOperator{\rk}{rank}
\DeclareMathOperator{\Tr}{Tr}

\DeclareMathOperator{\SU}{SU}
\DeclareMathOperator{\End}{End}

\newcommand{\R}{{\mathbb R}}
\newcommand{\C}{{\mathbb C}}

\nc\torus{{\mathbb{T}}}
\nc\reals{{\mathbb R}}
\nc{\ff}{{\mathbb F}}
\nc{\PP}{{\mathbb P}}
\nc{\complex}{{\mathbb C}}

\nc\inftyeq{\overset{\infty}{=}}

\usepackage{tikz}
\usetikzlibrary{positioning}
\usetikzlibrary{calc}
\usetikzlibrary{decorations.pathreplacing}

\definecolor{newred}{HTML}{ff382e}
\definecolor{newgreen}{HTML}{549641}
\definecolor{newblue}{HTML}{4c4cfc}
\definecolor{neworange}{HTML}{c98702}

\usepackage{etoolbox}

\begin{document}

\title{\fontsize{22pt}{26pt}\selectfont On the minimum length of permutation-invariant codes}
\author{%
   \IEEEauthorblockN{{\sc Alexander Barg}\\
   \hspace*{.18in} University of Maryland, College Park, USA, abarg@umd.edu
}
 }

\maketitle

\maketitle

\begin{abstract} We prove a Hamming-type bound on the length of $K$-dimensional permutation invariant (PI) qubit codes, showing that correcting $t$ errors necessarily requires length $n\ge Kt^2(1-o(1))$. For $K=2$, the shortest known codes in this family have lengths about $4t^2$ for all $t\ge 1$, leaving a factor-of-two gap between the bound and the known constructions. 
\end{abstract}

\section{PI codes}
Quantum codes invariant under permutation of physical qubits (PI codes for short) were introduced in \cite{ruskai-polatsek} and studied recently in \cite{ouyangPI}, \cite{Aydin2024}, \cite{Bond2026}. PI codes are particularly suitable for correcting deletion errors since by definition,
their error tolerance does not depend on the location of particle losses \cite{ouyangDeletion}. They are also relevant for the
study of photon losses in bosonic codes due to an equivalence between PI and fixed-excitation Fock state codes established recently in \cite{Aydin2026}.

To define a PI code, for integers $0\le r\le n$ let 
  $$
  D_r=\frac1{\sqrt{\binom nr}}\sum_{x\in\{0,1\}^n, \,|x|=r} \ket x$$
  be a Dicke state. Such states as well as all other permutation-invariant
states are ground states in the ferromagnetic Heisenberg model. Consider the space of symmetric tensors $\cH=\mathrm{Sym}^n (\C^2)$ spanned by $\{D_r, r=0,1,\dots, n\}$ and let $N=n+1$ denote its dimension.
  A $K$-dimensional PI code $Q(n,k,d)$ is a subspace of $\cH$ with the basis 
   $$
   \ket {c_i}=\sum_{r=0}^n \alpha^{(i)}_r D_r, \quad i=0,1,\dots,K-1.
   $$
 The distance $d$ of the code is defined in the beginning of the next section.

One of the main open problems concerning PI codes is finding the minimum number of physical qubits required to correct $t$ errors, i.e., the minimum length of a $Q(n,k,d=2t+1)$ code. Until recently, it was not known whether
the length of codes correcting $t$ errors necessarily grows faster than $\Theta(t)$. Our main result is the following.
\begin{theorem}
For every $K\ge 2$, the minimum length of PI codes correcting $t$ errors satisfies
  \begin{equation}\label{eq: liminf}
  \liminf_{t\to\infty}\frac{n_{\min}(t)}{t^2}\ge K.
  \end{equation}
\end{theorem}
Together with the construction of \cite{ouyang2017permutation}, which gives PI codes correcting $t$ errors with $n=(2t+1)^2(K-1)$, this yields
\begin{equation}\label{eq: 2D codes}
K\le\liminf_{t\to\infty}\frac{n_{\min}(t)}{t^2}\le \limsup_{t\to\infty}\frac{n_{\min}(t)}{t^2}\le 4(K-1).
\end{equation}

Several works attempted to construct short PI codes. 
For $K=2$ the best known construction, \cite{Aydin2024}, gives codes of length $4t^2+2t+1$, which is shorter by $2t$ than the cited construction of \cite{ouyang2017permutation}.

The proof of the bound in Eq. \eqref{eq: liminf} comprises two steps, the derivation of a Hamming-type bound in Corollary~\ref{cor: Hamming bound} and subsequent asymptotic analysis for $t\to\infty$, leading to the above inequalities. We generally follow Delsarte's roadmap \cite{Delsarte1972Bounds} (Appendix~\ref{sec:Delsarte}), although asymptotic analysis is more involved than for the Hamming space. 
We focus on the qubit case; extension of the general Hamming bound \eqref{eq: bound} to arbitrary local dimensions $q\ge 2$ is relatively straightforward. We further comment on this in Remark~\ref{rem: qdits}.

\section{The Hamming bound}

Under the conjugation action of $\SU(2)$, the operator space 
$\End(\cH)$ is decomposed into a multiplicity-free direct sum of mutually orthogonal subspaces (sectors),
  \begin{equation}\label{eq: direct sum}
  \End(\cH)=\bigoplus_{r=0}^n W_r,
  \end{equation}
where the dimension of the sectors is $\dim W_r=d_r:=2r+1$ for all $r$. This decomposition supports a theory of weight enumerators of PI codes
in the form presented in \cite{KubischtaTeixeira2026}; in particular, we say that $Q$ has distance $\ge d$ if it detects all operators in 
    $$
  \cE_t=\bigoplus_{r=0}^{d-1} W_r 
  $$
in the Knill--Laflamme sense, i.e., if $PEP=c_EP$ for all $E\in \cE_{d-1}$, where $P$ is the code projector.
 At the same time, seeking to prove bounds on codes, we wish to argue in terms of error operators of a particular multiplicity and the associated notion of the code distance. The correspondence between the direct sum decomposition \eqref{eq: direct sum} and error weights can be formally established as shown, for instance, in \cite[App.~B]{KubischtaTeixeira2026}. Let $F_t\subset \End(\cH)$ be the span of all physical errors supported on at most $t$ qubits and let
$\Pi_\cH$ be a projection from $(\C^2)^{\otimes n}$ onto $\cH$. Define the map 
   $$
   \Phi:F_t \to \cH, \quad E\mapsto (\Pi_\cH E \Pi_\cH)|_\cH,
   $$
where $|_{\cH}$ restricts the domain of the operators to $\cH$. Then \cite[Thm.~B1]{KubischtaTeixeira2026} establishes the desired correspondence, showing that
  $$
  \Phi(F_t)= \bigoplus_{r=0}^t W_r.
  $$
Relying on this identification, below we will conflate operators in $\cE_t$ and errors of weight $\le t$.

\subsubsection{Nondegenerate codes} If $Q$ is a nondegenerate $t$-error-correcting code, a bound of the form $n\gtrsim 2t^2$ can be obtained by a straightforward rank counting argument. Let $V_t:=\dim\cE_t=(t+1)^2$ and let us fix an
orthonormal basis $E_1,\dots,E_{V_t}$ of $\cE_t$.
 For an orthonormal logical basis
$\ket{c_i}, i=0,\dots,K-1$, by the Knill--Laflamme conditions we have
\setlength{\abovedisplayskip}{4pt}
\setlength{\belowdisplayskip}{4pt}
  $$
  \braket{c_i|E_\alpha^\dagger E_\beta |c_j}=\delta_{ij}G_{\alpha\beta},
  $$
where $G=(G_{\alpha\beta})$ is a positive semidefinite matrix, which is also nonsingular by the nondegeneracy assumption. The spaces $E_\alpha \ket{c_i}, \alpha=1,\dots V_t$ are pairwise
orthogonal, and thus
    $
    K \rk G=K(t+1)^2\le n+1
    $
    or
    \begin{equation}\label{eq: 2t^2}
    n\ge K(t+1)^2-1.
    \end{equation}
In particular, for $K=2$ we obtain $n\ge 2t^2+4t+1$. 

\subsubsection{The general case}
The full-rank assumption of the previous section does not hold for degenerate codes. It is nevertheless possible to derive an analog of the Hamming bound following the roadmap in the Appendix \ref{sec:Delsarte}. To derive the bound, we rely on the theory of the MacWilliams transform for PI codes developed recently in \cite{KubischtaTeixeira2026,Teixeira2026Orthogonal}. 
Choose some Hilbert-Schmidt orthonormal bases $E_{r,m}$ of the spaces $W_r$ and
define the {\em twirling operators} acting on $\cL(\cH)$ by conjugation:
  \begin{equation}\label{eq: T}
  \sT_r(X)=\sum_{m=0}^{d_r} E_{r,m}^\dag X E_{r,m} \;\;0\le r\le n
  \end{equation}
As one of the main results, Teixeira \cite{Teixeira2026Orthogonal} proved that the eigenvalues of the operators $\sT_r|_{W_a}$ have the form $\lambda_{r,a}=\frac{d_r}{N}R_r(a),$ where $R_r(a)$ is a Racah polynomial of degree $r$ and $d_r:=2r+1$. The Racah polynomials form a family of discrete orthogonal polynomials on $\{0,1,\dots,n\}$. Their properties are listed in \cite[Sec.9.2]{KoekoekLeskySwarttouw2010} and \cite{Teixeira2026Orthogonal}. We will need the orthogonality relation \cite[App.B.B]{Teixeira2026Orthogonal},
   \begin{equation}\label{eq: Racah-orth}
   \sum_{a=0}^n \frac{d_a}{N^2} R_r(a)R_{r'}(a)=\frac{\delta_{rr'}}{d_r}; \quad \|R_r(a)\|_2^2=\frac 1{d_r}
   \end{equation}
(assuming the normalization $R_r(0)=1$) 
and the explicit expression \cite[Eq.(A.9)]{Teixeira2026Orthogonal}
  \begin{multline}\label{eq: Racah}
R_r(a)= \sum_{k=0}^{\min(r,a)}\frac{(-1)^k}{(k!)^2}\\ \times\prod_{j=0}^{k-1}
\frac{(r(r+1)-j(j+1))(a(a+1)-j(j+1))}{n(n+2)-j(j+2)}.
  \end{multline}
Next, suppose that $Q$ corrects $t$ errors, choose an integer $\ell\le t$, and put
  $$
  B_\ell=\bigoplus_{r=0}^\ell W_r, \quad \dim(B_\ell)=(\ell+1)^2.
  $$
Define the {\em Lloyd polynomial}
  \begin{equation}\label{eq: Lloyd}
  h(a):=\sum_{r=0}^\ell d_r R_r(a).
  \end{equation}
Since the system $R_r(a)$ is orthogonal, using \eqref{eq: Racah} 
we can write
  \begin{equation}\label{eq: h(a)}
  h(a)^2=\sum_{r=0}^{2\ell} g_rd_r R_r(a)
  \end{equation}
for some coefficients $g_r$. Next, let $\sT=\sum_{r=0}^\ell\sT_r$ and note that, since the eigenvalue of $\sT$ on $W_a$ is $\frac{h(a)}{N}$, we have
  \begin{equation}\label{eq: T^2}
  \sT^2=\frac 1N \sum_{r=0}^{2\ell} g_r\sT_r.
  \end{equation}
Indeed, on each $W_a$, the right-hand side acts as 
  $$
  \frac 1N\sum_r g_r\frac{d_r}N R_r(a)I_{W_a}=\frac{h(a)^2}{N^2}I_{W_a},
  $$
  which is precisely the action of $\sT^2$.
By \eqref{eq: Racah-orth}, we also have 
  \begin{equation}\label{eq: g_a}
  g_r=\sum_{a=0}^n \frac {d_a}{N^2} h(a)^2 R_r(a), \quad 0\le r\le2\ell.
  \end{equation}
By orthogonality \eqref{eq: Racah-orth} we obtain $g_0=h(0)=(\ell+1)^2$. Below we put $g_r=0$ for $r>2\ell$ by definition.

Let $\Pi_a:\End(\cH)\to W_a$ be the orthogonal Hilbert-Schmidt projection.
Following \cite[Eqns.(25),(26)]{KubischtaTeixeira2026}, define two sets of numbers that are formally analogous to the weight enumerators of the code:
  $$
  A_a=\|\Pi_a(P)\|^2_{\mathrm{HS}}, \quad B_a=\langle P,\sT_a(P)\rangle.
  $$
Plainly, $A_a\ge 0$ and $A_0=\frac{K^2}{N}>0$. 

\begin{lemma}\label{lemma: trace_id}
    \begin{equation}\label{eq: trace_id}
        \sum_{a=0}^n h(a)^2 A_a=\frac NK\sum_{a=0}^n g_a A_a,
    \end{equation}
\end{lemma}
\begin{proof}
We will evaluate $\|\sT(P)\|^2_{\mathrm{HS}}$ in two ways, by sectors and by twirls.
First, by equivariance and Schur's lemma, $\sT$ acts as a scalar on each $W_a$, and the corresponding eigenvalue equals $\sum_a \lambda_{r,a}=\sum_a h(a)/N$. By the superoperator spectral theorem,
$\sT$ can be decomposed as
   \begin{equation} \label{eq: T sectors}
  \sT=\sum_{a=0}^n \frac{h(a)}{N}\Pi_a.
  \end{equation}
Since the sectors $W_a$ are pairwise orthogonal, $\langle\Pi_a(P),\Pi_{a'}(P)\rangle_{\mathrm{HS}}=\delta_{aa'}A_a$, and Eq.~\eqref{eq: T sectors} implies that
  $$
  \|\sT(P)\|^2_{\mathrm{HS}}=\frac 1{N^2}\sum_{a=0}^n h(a)^2\|\Pi_a(P)\|^2
  =\frac 1{N^2}\sum_{a=0}^n h(a)^2 A_a.
  $$
On the other hand, we note that 
   $$
   \sT_r^\dag(X)=\sum_m E_{r,m}X E_{r,m}^\dag=\sT_r(X)
   $$
since $(E^\dag_{r,m})$ forms an orthonormal basis of $W_r$ and $\sT_r$ does not depend on the choice of the basis. Thus, $\sT_r$'s are self-adjoint, and consequently so is $\sT$.   
Now from \eqref{eq: T^2} we obtain 
   \begin{align*}
   \|\sT(P)\|^2_{\mathrm{HS}}&=\langle P,\sT^2(P)\rangle=\frac1N\sum_{r=0}^{2\ell} g_r\langle P,\sT_r(P)\rangle\\&=\frac 1N\sum_{r=0}^{2\ell}g_rB_r.
   \end{align*}
The final step is to replace $B_r$ by $A_r/K$. The errors up to $2\ell$ are assumed
detectable, which implies that $PE_{a,m}P=\lambda_{a,m}P$. Using this,
  \begin{align*}
  A_r&=\sum_m |\Tr(E_{r,m}^\dag P)|^2=\sum_m|Tr(PE_{r,m}P)|^2\\
  &=K^2\sum_m|\lambda_{r,m}|^2.
  \end{align*}
Further,
  \begin{align*}
      B_r&=\sum_m\Tr(PE_{r,m}^\dag PE_{r,m})=\sum_m\|PE_{r,m}P\|^2_{\mathrm{HS}}\\
      &=
  K\sum_m|\lambda_{r,m}|^2.
  \end{align*}
Thus, $A_r=K B_r$ for $r\le 2\ell$; since $g_r=0$ for $r>2\ell$, the proof is complete.
\end{proof}
Relation~\eqref{eq: trace_id} yields the main result of this section.
\begin{corollary}[Hamming bound]\label{cor: Hamming bound} Let $Q[[n,K,\ge 2\ell+1]]$ be a permutation invariant code.
Suppose that $h(a)\ne 0$ for $0\le a\le 2\ell$, then
    \begin{equation}\label{eq: bound}
    K\le (n+1) \max_{0\le a\le 2\ell}\frac{g_a }{h(a)^2}.
    \end{equation}
\end{corollary}
\begin{proof} For all $a$ we have
   $$
\sum_{a}h(a)^2A_a\ge h(0)^2A_0>0, \quad g_a\le\Big(\max_{0\le a'\le 2\ell}\frac{g_{a'} }{h(a')^2}\Big) h(a)^2.
   $$
Now divide \eqref{eq: trace_id} by its left-hand side and replace all $g_a$'s in the numerator by the above estimate.
\end{proof}
The following proposition shows that, within the considered approach, the Lloyd polynomial gives the best bound, and the right-hand side of \eqref{eq: bound} is never smaller than $(n+1)/(\ell+1)^2$. 
This implies that Hamming-type bounds cannot improve upon the bound for nongenerate codes \eqref{eq: 2t^2}.
\begin{proposition}
Let $c_0,\dots,c_\ell\in\mathbb R$ and $h_c(a)=\sum_{r\le\ell}c_rR_r(a)$. Define $g^{(c)}_r$ by
\[
h_c(a)^2=\sum_{r\le2\ell}g^{(c)}_rd_rR_r(a).
\] Then Corollary~II.2 holds with $(h,g)$ replaced by $(h_c,g^{(c)})$, and
\[
\max_{0\le a\le2\ell}\frac{g^{(c)}_a}{h_c(a)^2}\ \ge\ \frac{g^{(c)}_0}{h_c(0)^2}\ \ge\ \frac1{(\ell+1)^2},
\]
with equality in the second inequality if and only if $c_r\propto d_r$. 
\end{proposition}
\begin{proof}
Define the operator $\cT_c=\sum_{r\le\ell}\frac{c_r}{d_r}\cT_r$. It is self-adjoint and its eigenvalues
on $W_a$ are $h_c(a)/N$, so the proofs of Lemma~\ref{lemma: trace_id} and Corollary~\ref{cor: Hamming bound} apply unchanged. By \eqref{eq: Racah-orth}        
     $$
     g^{(c)}_0=\sum_a\frac{d_a}{N^2}h_c(a)^2=\sum_r\frac{c_r^2}{d_r},
     $$
and $h_c(0)=\sum_rc_r$. By Cauchy--Schwarz,        
    $$
    \Big(\sum_rc_r\Big)^2\le \sum_r \frac{c_r^2}{d_r}\;\sum_r d_r
    =(\ell+1)^2\sum_r \frac{c_r^2}{d_r}.\qedhere
    $$
\end{proof}

\begin{remark}\label{rem: qdits} The MacWilliams theory of \cite{Teixeira2026Orthogonal} covers PI codes in $\cH_q:=\mathrm{Sym}^n (\C^q)$, and Lemma~\ref{lemma: trace_id} and Corollary~\ref{cor: Hamming bound} extend with the same proofs. We have $\dim(\cH_q)=D_n,$ with $D_n:=\binom{n+q-1}{q-1}$. 
The subspaces $W_r$ become the irreducible $SU(q)$-sectors of $\operatorname{End}(\cH_q)$, of dimension $d_r=D_r^2-D_{r-1}^2$. We do not pursue the qudit case here; see \cite{zhang2026optimallengthspermutationinvariantquantum} for an alternative approach to bounds for qudit PI codes.
\end{remark}

\section{The \texorpdfstring{large-$t$}{} regime}\label{sec: large t}
Suppose that the code corrects $t$ errors and let $\ell\le t$. We will first prove a lower bound on $n$ assuming that $\ell\to\infty$ and $n/\ell^2\to c\ge\sqrt 3$ and then argue that this assumption is not restrictive.
\begin{theorem}\label{thm: Kt^2} Let $\{Q[[n,K,d=2t+1]]\}_n$ be a sequence of permutation invariant codes of increasing length. Suppose that $\ell\le t, \ell\to\infty$ and $n/\ell^2\to c\ge \sqrt 3$, then
  $$
  n\ge K\ell^2(1-o(1)).
  $$
\end{theorem}
\noindent The proof proceeds by showing that the maximum on the r.-h.s. of \eqref{eq: bound} behaves as $\ell^{-2}$ as $\ell\to\infty$.

\begin{lemma}\label{lemma: Racah_asymp} For every fixed $C\in(0,\infty)$, we have
   $$
       \sup_{0\le r,a\le C\ell}\Big|R_r(a)- J_0\Big(\frac{2(r/\ell)(a/\ell)}c\Big)\Big|\to 0,
       $$
where $J_0$ is the Bessel function of the first kind.
\end{lemma}
\begin{proof}
    Consider the sum in \eqref{eq: Racah} and assume that $r,a\le C\ell$. Then
    $$
    0\le r(r+1)-j(j+1)\le C(C+1)\ell^2
    $$
and similarly for $a$. At the same time, $n(n+2)-j(j+2)\ge \frac{c^2}2\ell^4$ for sufficiently large $\ell$ and every $j$. 
Thus, for all $k\ge0,$ the $k$th term in the sum \eqref{eq: Racah} is at most $\frac{B^k}{(k!)^2}$ in absolute value, where $B:=\frac {2C^2(C+1)^2}{c^2}$ . Note that if $\ell\to\infty, r/\ell\to u, a/\ell\to v$, then
   $
   \sum_{k=0}^{\min(r,a)}{B^k}/{(k!)^2}
   $
is finite. 

Now let $k<M$ for some constant $M$. For every fraction in the product, the denominator behaves as $(c\ell)^2(1-o(1))$; dividing the numerator by $\ell^2$, we obtain
  $$
  \frac{r(r+1)-j(j+1)}{\ell^2}\to u^2, \;\frac{a(a+1)-j(j+1)}{\ell^2}\to v^2.
  $$
Now letting $M\to\infty$, we claim that every term in the sum (series) \eqref{eq: Racah} converges to
  $$
  \frac{(-1)^k}{(k!)^2} \Big(\frac{(r/\ell)(a/\ell)}{c}\Big)^{2k}.
  $$
For all $k\ge 0$, these terms match the terms in the power series for the Bessel function $J_0(z)=\sum\frac1{(k!)^2}(-\frac14z^2)^k$ \cite[10.2.2]{NIST:DLMF}.
By dominated convergence, the series itself also converges to the Bessel function. The proof is complete.
\end{proof}

Using this lemma, we will derive the asymptotic scaling of ${h(a)}$ and ${g_a}$. First, let us divide \eqref{eq: Lloyd} by $\ell^2$ and view the resulting expression on the right as a Riemann sum for the variable $z=r/\ell$. Then
  \begin{equation}\label{eq: J_1}
  \frac{h(a)}{\ell^2}\to H_c(u):=\int_0^1 2z J_0\Big(\frac{2zu}{c}\Big)dz=\frac{ J_1(2u/c)}{u/c},
  \end{equation}
where the last equality forms a particular case of \cite[10.22.10]{NIST:DLMF}. Note that the convergence is uniform on $a$ within any bounded interval. For future use, we also note that $H_c(u)$ is related to the Fourier transform of the uniform density on the unit circle $D=\{x\in\R_2: |x|\le 1\}$. Indeed, let $f:=\1_D/\pi$ and compute
  \begin{align}\label{eq: Fourier_disk}
  \widehat f(\xi)&=\frac 1\pi\int_D e^{-i\xi\cdot x}dx=\frac 1\pi\int_0^1\int_0^{2\pi} e^{-i|\xi|r\cos\theta} r\,d\theta\, dr \notag\\
  &= 2\frac{J_1(|\xi|)}{|\xi|} \quad\text{(cf. \eqref{eq: J_1}},
  \end{align}
noting that this is a radial function of the real variable $z=|\xi|$. 

Next we turn to deriving asymptotics of $g_r$.
\begin{lemma}\label{lemma: uniform_g}
    Let 
    $$
    L(u)=\frac2{\pi}\Big(\arccos\frac u2-\frac u2\sqrt{1-\frac {u^2}4}\Big),
    $$
    then as $\ell\to\infty$,
    $$
    \sup_{0\le r\le 2\ell}\Big|\frac {g_r}{\ell^2}-L(r/\ell)\Big|\to 0.
    $$
\end{lemma}
\begin{proof} Notice that, once we set $r=0$ in \eqref{eq: g_a}, the sum on the right equals $(\ell+1)^2.$
Thus, the set of weights $w_b:=\frac{d_bh(b)^2}{N^2(\ell+1)^2},b=0,\dots, n$ defines a probability measure, which we will assume supported on 
    $n+1$ points $b/\ell$, i.e., 
    $$
    \nu_{n,\ell}:=\sum_{b=0}^nw_b\delta_{b/\ell}.
    $$
As $\ell\to\infty$, the sequence $\nu_{n,\ell}$ converges weakly to the measure with density
  $$
  \rho_c(v)=\frac{2v}{c^2} H_c(v)^2, \quad 0\le v<\infty.
  $$
  Indeed, note that 
  $$
  \ell w_b=\frac{2b+1}{\ell}\frac{\ell^4}{N^2}\Big(\frac{h(b)}{\ell^2}\Big)^2\longrightarrow \frac{2b/\ell}{c^2}
  H_c(b/\ell)^2,
  $$
and thus,
  $w_b=\frac 1\ell\rho_c(b/\ell)+o(1/\ell)$ uniformly on any bounded interval. Now, let $\varphi$ be a continuous, compactly 
  supported function, then $\sum_b\varphi(b/\ell)w_b$ can be viewed as a Riemann sum, and thus, we 
  obtain\footnote{formally, this argument implies convergence on any bounded interval. To pass to the limit,
  we use the fact that the sequence of measures $\nu_{n,\ell}$ is uniformly tight (given $\epsilon>0$, there is  $z_0=z_0(\epsilon)$ such that $\nu_{n,\ell}((z_0,\infty))<\epsilon$ for all sufficiently large $\ell$), 
  which together with $|R_r(a)|\le 1$ controls the tails. }
  $$
  \int \varphi d\nu_{n,\ell} \longrightarrow \int_{0}^\infty \phi(v)\rho_c(v)dv.
  $$
$\rho_c(v)$ itself is a probability measure: orthogonality of Bessel functions \cite[10.22.55]{NIST:DLMF} implies that
  $$
  \int_0^\infty \rho_c(v)dv=2\int_0^\infty\frac{J_1(z)^2}{z}dz=1.
  $$
Coupled with Eq.~\eqref{eq: g_a} and Lemma~\ref{lemma: Racah_asymp}, this argument shows that
   $$
   \sup_{0\le r\le 2\ell}\Big|\frac{g_r}{\ell^2}- \cL(r/\ell)\Big|\to 0, \quad \cL(u):=\int_0^\infty \rho_c(v)J_0(2uv/c)dv.
   $$

Next, use \eqref{eq: Fourier_disk} to observe that $H_c(v)=\frac{J_1(2v/c)}{v/c}=\widehat f(z)$, where $z=2v/c$.
Substituting the expression for $\rho_c(v)$ and using Eq.~\eqref{eq: J_1}, we now can write
   $$
   \cL(u)=\frac12 \int_0^\infty z \widehat f(z)^2J_0(uz)dz.
   $$
On the other hand, let $C(u):=\frac 1\pi|D\cap (u+D)|$ be the intersection area of the disk $D$ with its shift by $u$ (say to the right). We have
   $
   \widehat C(u)=\widehat f(u)^2/\pi.
   $
Computing the inverse Fourier transform (in polar coordinates) and using the fact that the functions involved are radial, we find
  $$
  C(u)=\frac{1}{2\pi}\int_0^\infty\int_{0}^{2\pi} \widehat f(\rho)e^{i u z\cos \theta}z\,dz\, d\theta.
  $$
Using the equality $\int_0^{2\pi} e^{i u z\cos\theta}d\theta=2\pi J_0(u z)$ \cite[10.9.2]{NIST:DLMF}, we now find that $C(u)=\cL(u)$. A straightforward geometric calculation of the intersection area of two circles now recovers the expression for $L(u)$ in the statement. The proof is complete.  
\end{proof}

\noindent{\em Proof} {\rm(of Theorem~\ref{thm: Kt^2})}:
For brevity, we write $M:=\max_{0\le a\le 2\ell}\frac{\ell^2 g_a}{h(a)^2}.$ We will show that $M\to 1$ as $\ell\to\infty, n/\ell^2\to c$. First, assume that $c\ge \sqrt 3$.

We will use the following two observations valid for $0\le u\le2$:
\begin{enumerate}[label=(\roman*), leftmargin=*, align=left, labelsep=-3pt]
    \item $L(u)\le 1-u/2$. This follows since $L(u)$ is $\cup$-convex and $L(0)=1,L(2)=0$. 
    \item $H_c(u)\ge 1-\frac{u^2}{2c^2}.$ Indeed, let $X=(X_1,X_2)$ be a uniform random variable on the disk $D$. Then
     $$
     f_{X}(x)=(1/\pi) \1_{x\in D};\quad f_{X_1}(s)=\frac2{\pi}\sqrt{1-s^2}\1_{[-1,1]}(s).
     $$
Recall the Poisson integral for the Bessel function $J_1$:
    $$
    J_1(z)=\frac {2z}\pi\int_{0}^1\sqrt{1-s^2}\cos(zs)ds \;\;\text{\cite[10.9.4]{NIST:DLMF}}.
    $$
Therefore, using \eqref{eq: J_1}, we can write $H_c(u)={\mathbb E}[\cos((2u/c) X_1)]$ and subsequently use $\cos z\ge 1-z^2/2$ together with ${\mathbb E}X_1^2=1/4$ to obtain
  $$
  H_c(u)\ge1-\frac{2u^2}{c^2}{\mathbb E}X_1^2=1-\frac{u^2}{2 c^2}.
  $$
\end{enumerate}

\noindent
Taking (i) and (ii) together, we obtain
  $$
  H_c(u)^2-L(u)\ge \Big(1-\frac {u^2}{2c^2}\Big)^2-\Big(1-\frac u2\Big)=u\Big(\frac12-\frac u{c^2}+\frac{u^3}{4c^4}\Big)\ge 0
  $$
where the last inequality follows since for $c\ge \sqrt 3,$ the expression in the parentheses decreases for $u\in[0,2]$ and its value at 2 is positive.

Now observe that the uniform approximations in \eqref{eq: J_1} and in Lemma~\ref{lemma: uniform_g} imply that
   $$
   \max_{0\le a\le 2\ell}\Big|\frac{\ell^2 g_a}{h(a)^2}-\frac{L(a/\ell)}{H_c(a/\ell)^2}\Big|=\epsilon_{n,\ell}\to 0. 
   $$
We just proved that $L/H_c^2\le 1$ and thus, $M\le 1+\epsilon_{n,\ell}$. At the same time, for $a=0$ we have 
$\ell^2 g_0/h(0)^2=\ell^2/(\ell+1)^2\to 1$, implying that $M\ge 1-\epsilon_{n,\ell}.$ 
Thus, $M\to 1,$ and Eq.\eqref{eq: bound} implies that 
   $   n\ge K\ell^2(1-o(1)),$
   finishing the proof. \qed

Finally, we show that the assumption $n/\ell^2\to c$ in Theorem~\ref{thm: Kt^2} is not restrictive and thereby establish the asymptotic inequality \eqref{eq: liminf}. 
Arguing toward a contradiction, suppose that
a sequence of codes satisfies $t\to\infty$ and $n\le bt^2$ for some $b<K$. Choose $c_0$ such that
    $
    \max(b,\sqrt 3)<c_0<K
    $
and put $\ell_j=\lfloor \sqrt {n_j/c_0}\rfloor.$ Then $\ell_j\le t_j, \ell_j\to\infty$, and $\frac{n_j}{\ell_j^2}\to c_0$. Using \eqref{eq: bound}, we find
   $$
   K\le \frac{n_j+1}{(\ell_j+1)^2} M_{n_j,\ell_j}\to c_0<K,
   $$
a contradiction. We note that this argument also covers the sub-quadratic growth $n_j=o(t_j^2)$ since we have the freedom of choosing the auxiliary radius $\ell_j\asymp \sqrt{n_j}, \ell_j\le t_j$.

\section{Related works} The results in this work were obtained in November 2026. While this paper was being written, similar lower bounds on the length of PI codes were established in independent works by Zhang and Chen  \cite{zhang2026optimallengthspermutationinvariantquantum} and van Meer et al. \cite{vanmeer2026optimalboundspermutationinvariantquantum}. The arguments used in  \cite{vanmeer2026optimalboundspermutationinvariantquantum} and in the proof of Eq.~\eqref{eq: trace_id} in this work are similar. For general logical dimension, the asymptotic bounds in those works are slightly weaker than our result, namely, 
  $$
  \liminf_{t\to\infty}\frac{n_{min}}{t^2}\ge\begin{cases} (1/32e)K &\text{\cite[Eq.~(31)]{vanmeer2026optimalboundspermutationinvariantquantum}}\\
  4(K-1)/K &\text{\cite[Eq.~(10)]{zhang2026optimallengthspermutationinvariantquantum}}
  \end{cases}
  $$
compared to $\ge K$ in \eqref{eq: liminf}.
At the same time, the bound derived in \cite{zhang2026optimallengthspermutationinvariantquantum} includes the case of finite $t$. For $K=2$, their result has the form $n_{\min}\ge 2t^2+3t+2, t\ge1$, while we prove only a large-$t$ result that yields the same asymptotics. 

\vspace*{.1in}{\sc Acknowledgments.} The author is grateful to Arda Aydin and Dmitrii Nogin for helpful comments on the first draft. 

Asymptotic calculations in Sec.~\ref{sec: large t} were assisted by ChatGPT. The idea of this work and the other parts are due to the author.

This work was partially supported by NSF grant CIF-2526035.

\appendices
\section*{Appendix A: Classical Hamming bound}
\refstepcounter{section}
\label{sec:Delsarte}
Our proof of the Hamming bound for PI codes \eqref{eq: bound} follows the general idea of Delsarte's proof for classical codes. We recall it here (in a slightly different form) to make the link more transparent.

Let $C\subset\{0,1\}^n$ be a code with distance $\ge d$, where $0\le d\le n$. Let $B_\ell:=\{x:|x|\le \ell\}\subset \{0,1\}^n$ be the Hamming ball centered at 0 and denote its volume by $V_\ell=|B_\ell|$. Let $b:=\1_{\{x\in B_\ell\}}$ be its indicator function on $\{0,1\}^n$.
Note that
  $$
    g(z):=(b\ast b)(z)=|B_\ell\cap (B_\ell+z)|\ge 0
  $$
  and $g(0)=V_\ell$, $g(z)=0$ if $|z|>2\ell$. Clearly, if $d\ge 2\ell+1$, then 
    \begin{equation}\label{eq: c-c}
    \sum_{c,c'\in C}g(c-c')=|C|V_\ell.
    \end{equation}
    Further, let
$\widehat b(y):=\sum_{x\in \{0,1\}^n}(-1)^{x\cdot y}b(x)$ be the Fourier transform of $b$ and note that $\widehat b(0)=V_\ell$.

Since $\widehat b(y)^2=\widehat{g}(y)$, we can rewrite Eq.~\eqref{eq: c-c} using Fourier inversion on the left as follows:
 \begin{align*}
     |C|V_\ell&=\sum_{c,c'\in C}\frac 1{2^n} \sum_y \widehat b(y)^2(-1)^{y\cdot(c-c')}\\&=\frac 1{2^n}\sum_y \widehat b(y)^2
     \Big(\sum_{c\in C}(-1)^{c\cdot y}\Big)^2\ge \frac 1{2^n} \widehat b(0)^2|C|^2,
 \end{align*}
whence $|C|\le\frac{2^n}{V_\ell},$ as required. To recover the standard argument  \cite[Thm.~16]{Delsarte1972Bounds}, note that  $\widehat b(\cdot)$ is the Lloyd polynomial, which depends on its argument through its Hamming weight, so the above proof can be written in radial form.

\end{document}